# You Can’t Be “Unbiased” on a Moving Train: The Framing of Consensus in Truth Validation Frameworks on Online Platforms

**Aishik Saha**

*Department of Sociology, National and Kapodistrian University of Athens*

## 1. Background

In early 2025, Meta declared that it was ending its fact-checking program in the US. It framed this move as "time to get back to our roots around free expression", framing fact-checks as restriction on the freedom of expression of users (Kaplan, 2025). Meta has sought to follow X/Twitter’s example by introducing ‘Community Notes’, as a user-led approach to fact-checking (Meta). Many interpreted the changes as a way for Big Tech platforms to signal alignment with the incoming Trump presidency. The Trump administration followed the rhetoric up by imposing visa restrictions on five individuals linked which it accused of ‘organized efforts to coerce American platforms to punish American viewpoints they oppose’ (The Guardian Staff and Agencies, 2025). The objective of this paper is to use this transition to examine the broader contours of fact-checking, and contextualize it with the broader efforts of understanding the political economy of networked disinformation.

The field of disinformation studies has often framed the problem of disinformation as a problem of institutional authority (Bennett & Livingston, 2021). This emerges from the ‘cryptonormativity’ in the field that centres the liberal democratic (mostly western) experiences in the field and within disinformation studies (Harsin, 2024). Usually, the focus remains on specific actors who participate in the propagation and dissemination of disinformation (Zannettou, Sirivianos, Blackburn, & Kourtellis, 2019). In recent years dialogue between production studies and disinformation studies has been useful in examining the conditions under which disinformation is produced (Grohmann & Ong, 2024; Ong, Toward a worker-centered analysis in fighting disinformation: global south perspectives on the political economy of 'fake news', 2022). This has not only helped establish the social and financial motivations for engaging in the kind of ‘disinformation work’ (Ong & Cabañes, 2019; Udupa, 2024), but also helped in expanding the definition of disinformation beyond the confines of ‘fake news’ and ‘false claims’ (Rafael Grohmann, Rodrigues, Matos, Govari, & Amaral, 2022; Raval, 2021). Given the emerging controversies around fact-checking (and Trust & Safety work in general), we propose taking a similarly structural lens towards the same.

This is not to argue that fact-checking has previously been uncontroversial. One of the early critiques of fact-checking come from Joseph E. Uscinski and Ryden W. Butler (2013) where they argue, in the aftermath of the 2012 US Presidential elections, the methodological shortcomings of popular organizations like PolitiFact and Snopes that had taken the lead in debunking political claims during elections. This included the lack of standardized selection criteria, attempts to fact check causal arguments, combination of multiple statements into a single factcheck, and rating predictive arguments among others. A rejoinder by Amazeen (2015) pointed out that a majority of the methodological shortcomings and selection bias that Uscinski and Butler did not hold ground on closer analysis, but the criticisms were reflected in the changes in fact-checkers’ practices analysed in this paper. Importantly Meta’s integration of Third-Party Fact-Checking also incorporated the same by rejecting any attempts to factually engage with ‘opinions’.

A large body of literature on the effectiveness of fact-checks on the propagation of false claims and user beliefs in those claims has developed over the years (Cagé, Gallo, Hengel, Henry, & Huang, 2025; Aruguete, Calvo, & Ventura, 2025). A similarly growing body of literature has also started to address the precarity associated with fact-checking (Roberts & Koliska, 2025), variations among practices of fact checkers in the global north and south (Vinhas & Bastos, 2023), and the political economy of fact-checking as a whole. The paper takes these questions further by developing a more critical approach of how truth claims are evaluated within the context of the various mechanisms of fact-checking (or community notes).

Some of the questions that we hope to address over the course of this paper are as follows. First, the relationship between truth claims on online platforms and the various ways they interact with established norms of factuality on the platform. Second, how such claims are evaluated through community notes or by fact-checkers. Third, how the structures and mechanisms established for validation of such claims are shaped and influenced by the broader political economy.

## 2. Methods

This study employs a comparative qualitative research design to examine how different systems of truth validation operate within contemporary social media environments. Specifically, the research compares two institutional arrangements through which false claims are evaluated online: (1) platform-based, algorithmically mediated approaches to fact-checking, and (2) professional fact-checking organizations operating within journalistic and institutional frameworks. The objective here is not to measure the empirical accuracy of either system but to analyse the normative assumptions, platform governance frameworks, and labour processes through which credibility and neutrality are constructed.

We first focus on the procedural rules and assumptions embedded in its computational architecture. Materials analysed include platform documentation describing the Community Notes program on X/twitter, publicly available technical explanations of its ranking and visibility mechanisms, and open-source code segments describing scoring and contributor ranking procedures. We examine the note-ranking algorithm available open-source through a Critical Code Studies lens, especially focusing on how the notion of a ‘viewpoint diversity’ emerges as central to the code.

We then compare the approaches taken by professional fact-checking organizations through their own governance practices as well as the governance of third-party fact checking programs. The paper draws from semi-structured interviews with 17 individuals from India and Kenya currently employed at, or previously affiliated with, professional fact-checking organizations (FCOs). These interviews are supplemented by an analysis of the ‘Code of Principles’ of the International Fact-Checking Network.

Finally, the paper draws theoretical insights from existing literature on digital labour with a focus on establishing the nature of the labour performed by fact-checkers (or note raters) and their management. Situating both systems within the broader political economy of digital platforms enables the analysis to explore how mechanisms of truth validation contribute to stabilizing the information environment of social media platforms.

## 3. ‘Encoding’ Viewpoint Diversity

Critical Code Studies scholarship has encouraged for the interrogation of computer code along the lines of critical literary theory (Marino, 2020). This has enabled scholars to further analyse the impact of culture on source code (Bajer, 2021). While it is conventional to argue that computer code is a means of communication between a machine and a human, it also forms a means of communication between two or more humans. Rena Bivens (2015) uses the example of Facebook’s gendered classification of users demonstrating how despite allowing users to choose a wider variety of gendered identities at the interface level, the users are recoded back into a binary division of genders at the database level. Kevin Brock (2019) extends this argument in proposing a rhetorical study of computer code in order to understand the composition of computational operations. Primarily this includes “the persuasive arguments suggested through procedures by developers in order to convince others that such procedures are not only useful but optimal in order to anticipate particular computational and expressive activities.” (Brock, 2019, pp. 29-30). This methodological approach is in turn used to examine how the execution of code itself holds persuasive power over users at large and even beyond (Beck, 2016). Taken together, these approaches foreground code not as a neutral substrate, but as a site of governance, rhetoric, and power. In the following section, we draw on Critical Code Studies to examine X/Twitter’s Community Notes system, focusing on how its underlying computational mechanisms encode normative judgments about credibility, consensus, and participation, and how these judgments are operationalised and rendered authoritative through code.

X/Twitter’s Community Notes were first piloted in January 2021 as Birdwatch, a simple note-ranking system that allowed raters to rate which notes were helpful measured through a simple ratio of helpfulness ratings. The system has since gone through a number of iterations, especially since Elon Musk’s takeover of the platform when it was rebranded as Community Notes and made the main factchecking tool for the platform (Sankaran, 2022). The feature has invited its fair share of scrutiny especially in its inscription of true-false/real-fake binaries (Matamoros-Fernández & Jude, 2025). The Community Notes feature was also found to be severely linguistically imbalanced with South Asian languages that constitute 0.094% of notes representing about 4.9% of X/Twitter’s monthly-active users and over 25% of the world’s population (Bassett, 2025).

X/Twitter presents the Community Notes feature as a user-centred, collaborative, and transparent approach to factchecking instead of relying on professional third party factcheckers. In its guide, the platform highlights specifically that ‘contributors’ who are “are people on X, just like you”, that notes need to be rated as helpful by “people from diverse perspectives”, that X/Twitter believes in “giving people a voice”, and the “open-source” nature of the ranking algorithm and contributions improves transparency (X Community Notes). Despite Musk’s scathing criticism of Wikipedia (Leloup, 2025), Community Notes itself upholds the online encyclopaedia as a model of crowdsourced authentic information on its platform. There are apparent similarities or parallels between the two approaches with the ‘diverse perspectives’ requirement paralleling Wikipedia’s NPOV criteria, and both being centred around volunteered contribution from users. There are however significant differences between the two as we shall see shortly.

The key problem for X/Twitter as it presents, is to ensure that Community Notes aren’t compromised in their authoritativeness through ‘Coordinated Manipulation’. Despite the platform’s assertion that users decide which notes appear on tweets, users do not initially have even the ability to influence which notes appear. Users start off as raters upon signing up as a contributor on Community Notes, who must rate notes written by other more eligible contributors (X Community Notes). By providing valid ratings, i.e. a rating made (1) within the first 48 hours of a note’s creation, and (2) on a note that eventually ended up getting a Helpful or Not Helpful status, the contributor receives a Rater Helpfulness Score calculated as:

$$\textbf{Rater Helpfulness Score} = (s - (10 \times h)) / t$$

- $s$: the number of successful valid ratings made (valid ratings matching the final note status label)
- $-(10 \times h)$: a penalty of 10 for each note rated helpful with an extreme Tag-Consensus Harassment-Abuse Note Score
- $t$: the total number of valid ratings made by the contributor

In fact, while X/Twitter asserts that it doesn’t choose which notes show up on its platform, the source code of the platform segregates the users based on their helpfulness scores determined by their rating of existing notes on the platform (Baxter, 2025). The degree of self-selection is evident when we take into consideration that a rater’s helpfulness score only increases if they agree with the ultimate outcome on the platform, i.e. voting helpful on ‘Content Rated Helpful’ and voting not helpful on ‘Content Rated Not Helpful’ (despite themselves being unaware of the same at the given point).

```
helpfulnessScores[c.aboveHelpfulnessThresholdKey] = (
  (
    (
      (helpfulnessScores[c.crhCrnhRatioDifferenceKey] >= minCRHVsCRNHRatio)
      & (helpfulnessScores[c.meanNoteScoreKey] >= minMeanNoteScore)
    )
    | (
      pd.isna(helpfulnessScores[c.crhCrnhRatioDifferenceKey])
      & pd.isna(helpfulnessScores[c.meanNoteScoreKey])
    )
    | (
      pd.isna(helpfulnessScores[c.crhCrnhRatioDifferenceKey])
      & helpfulnessScores[c.meanNoteScoreKey] >= minMeanNoteScore
    )
  )
  & (helpfulnessScores[c.raterAgreeRatioKey] >= minRaterAgreeRatio)
  & (helpfulnessScores[c.raterAgreeRatioWithHarassmentAbusePenaltyKey]
     >= minRaterAgreeRatio)
)
```

*Figure 1: Segregation of users by their helpfulness score.*

The note scoring process is far from linear itself as the raw count of ‘helpful’ ratings is not believed by X/Twitter to be representative of what users from diverse perspectives will find useful in a community note. The Matrix Factorization (MF) algorithm draws upon Simon Funk’s (2006) approach that vectorizes latent preferences of each user and latent attributes of each movie. In the case of community notes the MF algorithm predicts how a user will rate a note (X Community Notes):

$$\hat{r}_{un} = \mu + i_u + i_n + f_u \cdot f_n$$

- $\hat{r}_{un}$: Prediction of how user (u) will rate note (n)
- $\mu$: Global intercept
- $i_u$: User intercept
- $i_n$: Note intercept
- $f_u \cdot f_n$: Latent factor interaction

The prediction is then measured (defined as a loss function) against how contributors actually rate the community note in order to ascertain if the note is helpful or not.

$$L = \sum (r_{un} - \hat{r}_{un})^2 + \lambda_i(i_u^2 + i_n^2 + \mu^2) + \lambda f(f_u^2 + f_n^2)$$

- $(r_{un} - \hat{r}_{un})^2$: prediction error (how far the model outcome is from actual ratings received)
- $\lambda_i(i_u^2 + i_n^2 + \mu^2)$: intercept regularization preventing ‘user bias’ from heavily influencing the outcome ($\lambda_i = 0.15$)
- $\lambda f(f_u^2 + f_n^2)$: alignment flexibility of users and notes with weaker regularization ($\lambda f = 0.03$)

A note is only defined as helpful (CRH) if $i_n > 0.40$ with a broad support requirement $f_n < 50$ (X Community Notes). What is critical here however is that community notes are structured in a manner that the vast majority of notes are excluded by design. Such an approach is justified by the platform as necessary for ensuring a diversity of viewpoints, which we shall now discuss.

Let us briefly look at how Community Notes define different perspectives:

> *Community Notes assesses "different perspectives" entirely based on how people have rated notes in the past; Community Notes does not ask about or use any other information to do this (e.g.*

> *demographics like location, gender, or political affiliation, or data from X such as follows or posts). This is based on the intuition that Contributors who tend to rate the same notes similarly are likely to have more similar perspectives while contributors who rate notes differently are likely to have different perspectives. If people who typically disagree in their ratings agree that a given note is helpful, it's probably a good indicator the note is helpful to people from different points of view.*

This ‘intuitive’ assertion is never justified by X/Twitter though it remains a key feature of community notes. Moreover, while it is explicitly stated that Community Notes doesn’t ‘ask’ users demographic information, it nonetheless segments users into categories at the level of the code based on their rating patterns.

Contributors are segregated through a deterministic, two-stage process that first infers a continuous latent alignment score and then applies fixed thresholds to assign discrete groups. In the first stage, the code infers a per-user alignment score by observing how admitted contributors evaluate vetted Community Notes that label content as misleading. Agreement with a note contributes the note’s latent factor, while disagreement contributes the sign-inverted factor. These signals are averaged across a contributor’s ratings, yielding a single scalar per user that encodes both direction (sign) and consistency (magnitude) of agreement, with a model-derived fallback used when behavioural evidence is insufficient. This figuratively collapses a wider matrix of ideology and perceived bias into a linear metric at the level of the code.

```
factorNotes["factor"] = factorNotes[c.coreNoteFactor1Key]

ratingsFromCbUsers = ratingsFromCbUsers.merge(
  factorNotes[[c.noteIdKey, "factor"]], on=c.noteIdKey
)
```

*Figure 2: Each rating is paired with the note’s pre-existing latent factor.*

```
inferredFactors = (
  ratingsFromCbUsers[[cbc.userIdKey, "signCorrectedFactor"]]
  .groupby(cbc.userIdKey)
  .agg("mean")
  .reset_index()
)
```

*Figure 3: Average to one scalar per contributor.*

In the second stage, the continuous alignment score derived previously is hard-thresholded into three discrete buckets using a fixed split point (FACTOR_SPLIT_POINT = 0.15). Users with finalFactor $< -0.15$ are assigned to the left bucket, users with $-0.15 \leq$ finalFactor $< 0.15$ to the middle bucket, and users with finalFactor $\geq 0.15$ to the right bucket, with intermediate boolean indicators (bucket_L, bucket_M, bucket_R). This segregation is applied uniformly to all downstream interaction types, including positive ratings, negative ratings, and linger actions, by merging finalFactor onto each action table and recomputing the same bucket logic, ensuring that every user interaction inherits a consistent latent alignment-based classification and that all subsequent eligibility checks operate over these fixed, code-defined group boundaries.

```python
for df in [posActionsWFactor, negActionsWFactor, actionsWFactor]:
  df["bucket_L"] = df["finalFactor"] < -FACTOR_SPLIT_POINT
  df["bucket_M"] = (df["finalFactor"] >= -FACTOR_SPLIT_POINT) & (
    df["finalFactor"] < FACTOR_SPLIT_POINT
  )
  df["bucket_R"] = df["finalFactor"] >= FACTOR_SPLIT_POINT
  df["bucket"] = "None"
  df.loc[df["bucket_L"], "bucket"] = "L"
  df.loc[df["bucket_M"], "bucket"] = "M"
  df.loc[df["bucket_R"], "bucket"] = "R"
  print(df["bucket"].value_counts(), flush=True)
```

*Figure 4: Categorisation of users into 'buckets'.*

What emerges from the above analysis are the embedded tensions, assertions, and assumptions that lie within the Community Notes source code. In fact, we can argue that many of the assertions made by the platform in its documentation are contrary to how the code executes. First, signing up to be a contributor to the Community Notes program itself doesn’t guarantee that their contributions will factor into the notes that are ultimately displayed on the platform. Instead, raters must demonstrate that they rate in a manner that is consistent with how notes are rated by existing qualified raters. One could reasonably expect such criteria to ensure contributors have a broad and shared understanding of what constitutes a ‘helpful’ note, but that isn’t the case which brings us to our second observation. The Community Notes algorithm quite explicitly collapses wider complexities of ideology and epistemic bias into a linear metric, then segregates users into ‘buckets’ in accordance to how they rate notes and especially if their ratings are usually opposed to each other. The design is also geared towards preventing the vast majority of notes from being shown on the platform regardless of factuality or necessity of the notes.

## 4. Fact-checking and the Question of Epistemic Authority

While Community Notes operationalizes credibility through a computational model centred on “diversity of perspectives,” professional fact-checking organizations appeal to a different logic of epistemic authority grounded in verification, sourcing, transparency, and journalistic procedure. At first glance, this model appears more positivist deriving authority from evidence, documentation, and methodological rigor rather than cross-ideological consensus. However, closer examination reveals that this distinction is less absolute than it initially seems. Just as Community Notes encodes balance through algorithmic segmentation and cross-bucket agreement, professional fact-checking institutionalizes a parallel commitment to appearing balanced through procedural transparency, editorial workflows, and reputational management. In both cases, neutrality is not simply discovered but constructed through structured processes. We are not the first to make this observation and this segment follows the conclusions drawn by Otávio Vinhas and Bastos (2023) already. Our contribution is rather regarding in pointing out that the question of ‘neutrality’ in fact-checking is not simply a question of platform governance, but a critical component of understanding capital flows through the application of theoretical lenses from the field of ‘Digital Labour’.

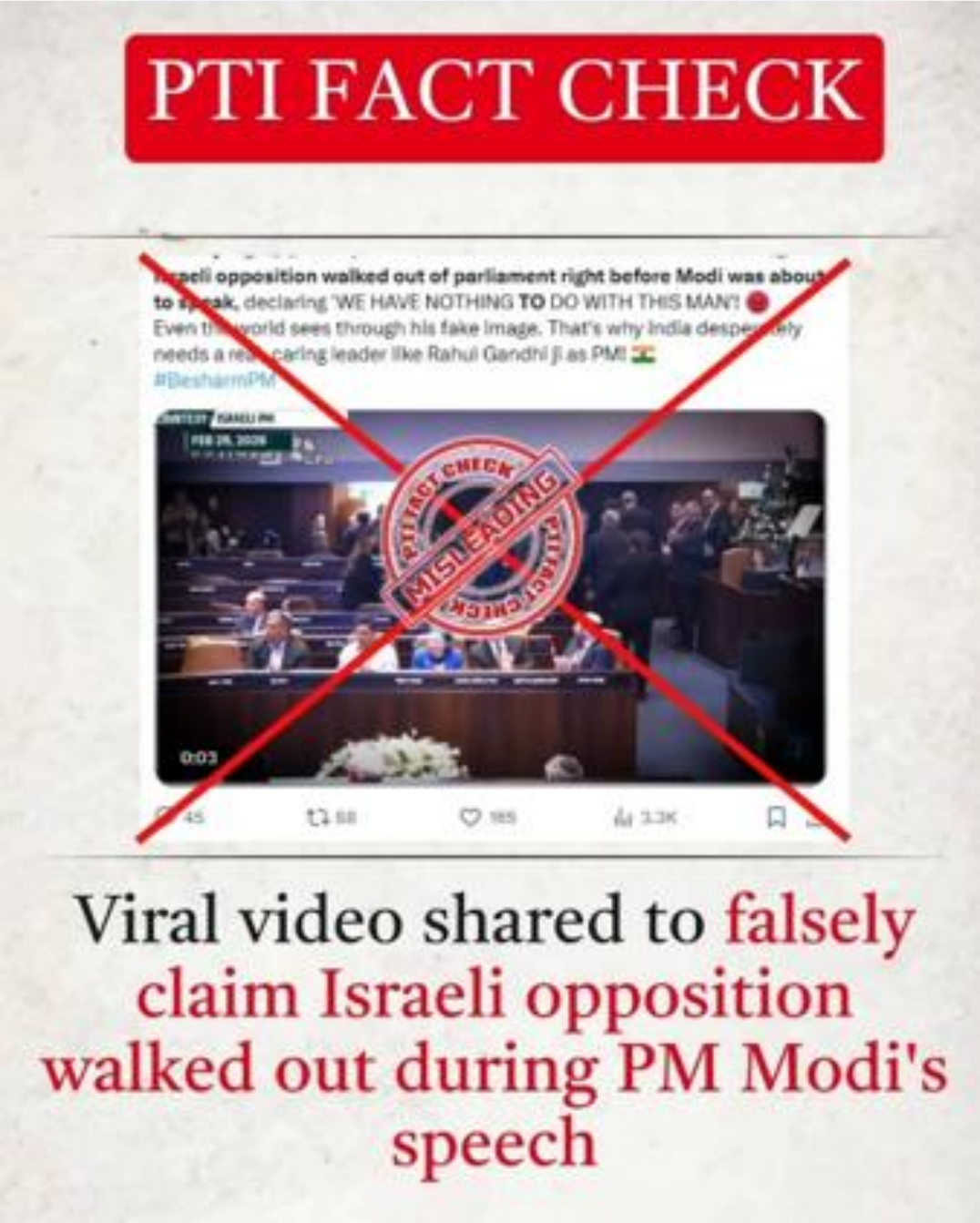

*Figure 5: Representative Sample of a 'Fact Check' from the Press Trust of India on Instagram (PTI Fact Check [pti_factcheck], 2026).*

The interviews helped us calibrate our understanding of Fact Checkers’ motivations and their own interpretations of the role they play within the broader information ecosystem. Importantly we try to determine the ways in which the labour that goes into the production of fact checks are structured. Our perception is that the fact-checking community has taken the earlier critiques made by Uscinski and Butler into account and structured their methods of selecting and addressing their claims accordingly. We find that a fact-check is very rarely a simple designation a claim as truthful or false, but rather the summarization of a systemic enquiry informed by the how widely a claim has circulated especially across social media platforms, the use of visual, audio, or audiovisual media attached to the claim, and finally if there are verifiable counterclaims available from authoritative sources. Once these broad range of criteria are satisfied, the fact-checking organizations produce a ‘fact-check’ usually containing a representative visual of the claim with a prominent misleading stamp attached to it, and shared across their profiles/pages on social media platforms.

## 5. Debiasing Through Workflows

In community notes we see how attempts to debias the platform and ensure that helpfulness ratings aren’t dominated by a particular viewpoint. This is driven by the apparent belief that ensuring a diversity of ratings on the platform will reduce the appearance of bias on the platform, and also lower the probability of manipulation of the ratings system by motivated actors. Fact-checking organisations do not share the risk of their algorithms being manipulated to the same extent, but they do have concerns of being labelled as biased. While many news publishers have had in-house fact-checking facilities, the 2016 US presidential elections and the deluge of disinformation that came along with it resulted in the growth of fact-checking as a field (Aspray & Cortada, 2019). Social media platforms began incorporating formal fact-checking systems in 2016, following the U.S. election, with widespread adoption and normalization occurring between 2018 and 2020. This however required fact-checking from a primarily editorial function, i.e. ensuring stories being published are factually correct, towards a more technocratic definition of transparency.

The socio-technical infrastructures that allow for fact-checking have been examined by Prerna Juneja and Tanushree Mitra (2022), who have highlighted six distinct stakeholder groups involved in the fact-checking process involved in a collaborative effort aimed at approximating the truth. They find that fact-checking goes beyond the production of debunking misleading claims, and requires a longer-term engagement with the framing of truth claims especially on social media platforms. These collaborative processes include editorial work, social media engagement work, long-term advocacy with policymakers and the public, as well as in-depth research work. Access to technologies (or restrictions on the same) at various levels of such collaboration are to be understood through their impact on such collaborative output.

In our interviews we found that those engaged in the fact-checking industry perceive a standardized workflow and the additional scrutiny it brings as critical to the stated goal of unbiased objectivity. This was specifically in the context of growing suggestions that their roles could be supplemented or even replaced by Community Notes like features or Artificial Intelligence. One deputy editor at a Kenyan Fact-Checking organization noted:

> *“Fact-checking can’t be crowdsourced in the way people imagine. I’ve seen how many layers of verification go into publishing a single check. Sometimes we spend hours confirming one small part of a whole claim. Even after that, editors often request revisions. That structured scrutiny matters. Community Notes just doesn’t have that.”*

Instead of ad-hoc addressing of claims, FCOs have taken to measuring and quantifying the ongoing circulation of disinformation across platforms and addressing selected claims among them. These selections themselves undergo a layer of scrutiny which in most of the cases we encountered matched the selection criteria posed by Meta for inclusion flagging as a part of its Third-Party Fact-Checking (3PFC) program (Meta, 2025). A wide range of tools (usually content libraries for Meta and TikTok) may be used to determine the relevant ones. Once determined, the fact checkers gather the available evidence on the claims until a relevant threshold is reached, after which the fact-check is published and disseminated.

Despite the qualitative nature of evaluating most claims, the process segregates and quantifies this evaluation in multiple stages. On asking the interviewees about how a typical workday proceeded, we found that the process of fact-checking could be mapped tentatively onto the former.

> *“I usually would start the day at 9:30 a.m. in the morning. Approximately the first hour would be for [data collection from] media monitoring and identifying viral claims on platforms… Around 10:30 a.m. we’d have a pitching session with the editor where we would put forward viral claims that we believed needed to be fact-checked. We’d have to justify why the particular claims need to be fact-checked and which ones were to be prioritized… Each of us would be assigned 2-3 claims to verify and assigned timelines for submissions. After submission, if the basics were correct, the editor would usually ask for more sources… usually local media [reports], police statements, or video-photographic evidence from first-hand sources… or in some cases they’d edit the language to reflect a more neutral stance on the issue. Sometimes this process would go on for 1-2 rounds before publication.”*

Part of the objective of this layered form of scrutiny is seemingly to ensure that not only are the fact-checks publicly verifiable, but also aren’t perceived to be biased. FCOs attempt to make reproducibility of the fact-check the distinguishing feature of their role. What we mean is that while fact-checking information presents as a discrete, often abstracted, process, the procedural breakdown allows for the process to be replicated with similar results. This suggests the commodification of the fact-check itself.

Our understanding presents the fact-check as a composite outcome of continuous and overlapping systems of review of information available online with standardized metrics for categorization as needed.

> *“It’s not simply enough that you are identifying that a particular claim on the internet is wrong. People reading your fact-check should be able to verify it for themselves by going through the links. Editors will almost always reject if you file a report which consists information that isn’t verifiable*

> *in public. Ideally your fact check should have multiple sources from a wide spectrum of perspectives, but that isn’t always possible.”*

Fact-checking organizations (FCOs) increasingly frame their work not simply as identifying verifiable falsehoods, but as improving public media literacy. Rather than only responding to misinformation, they see themselves as enabling users to critically evaluate information independently. This is at least partly strategic given that it allows the FCOs to establish the market standards against which their products can be measured.

> *“As fact-checkers it is impossible for us to address or investigate everything that is reported. By developing the ability of youth to engage with social media critically, we can ensure that even when we are unable to address false claims directly, there will be criticism of false news in online spaces… In our [Bengali] language as well as other regional languages in India, you have very little scope for direct intervention for fact-checking since the media markets are very small. So, it makes sense to do these workshops or courses to help address fake news and false claims in these communities.”*

## 6. Journalism Ethics and Platform Logics

Beyond the socio-technical infrastructure, it is also important to take into account the political economy that shapes fact-checking. Thales Lelo (2022) notes how organisational environment, especially can shape priorities and activities of fact-checking organisations. In the case of fact-checking units of news portals, their stability as media conglomerates allows them some degree of flexibility but are also restrained by their integration into media organisations. Independent fact-checking start-ups are required to depend on hybrid financial models which requires them to develop products that corporate entities may fund, and prioritise visibility. These structural pressures are utilised by Big Tech platforms which use their resources to mould fact-checking practices especially in countries of the Global South. Vinhas and Bastos (2023) also find that fact-checkers engage in ‘bothsideism’ in order to balance out their social media presence across political partisan divides, focus on ‘viral’ claims, and increasingly adhere to the standards imposed by the third-party fact checking contracts forcing them at act like content moderators.

Those we interviewed had primarily (with the rare exception) come from a background in journalism, either through training at university or having joined a newsroom straight out of university. The contrast between the structural incentives of the platform and the journalistic ethos of fact-checkers help discern the tensions embedded within the process of a fact check itself. One interviewee who was formerly employed as a scientific researcher and scriptwriter at an FCO for several months noted some of the structural challenges she had faced:

> *“I studied biological sciences at university… I joined [FCO where she worked] as a researcher and scriptwriter. I worked on production of content mainly related to medical misinformation mainly for short and long-form videos on YouTube. I was also responsible for verification of claims related to medicine or health usually by reviewing existing scientific literature regarding the claims… Rather than bias I feel that medical content requires certain nuance. This doesn’t perform well on social media platforms especially if the videos go too deep into the scientific details. Some claims are based on one or two studies, but scientific consensus requires a much longer [process]. A simple fact-check of true or false can leave out the nuance, especially when we are asked to clearly state just the ‘facts’.”*

This question of the erasure of nuance is important as fact-checks attempt to fit broad, often multidimensional, discussions into a handful of neat categories. We encounter it here in the context of the broader mediated discourse on medicine and science. Some FCOs have recognized the need and instead pivoted towards ‘prebunking’ strategies. Prebunking refers to pre-emptively exposing audiences to misinformation/disinformation techniques or possible versions of misleading claims along with explanations, so that they can recognize and resist similar misinformation in the future (Roozenbeek,

Linden, & Nygren, 2020). Usually, audiences are familiarized with the anatomy of false claims, organized misinformation/disinformation campaigns, and pre-emptive messaging on key events.

One interviewee who had formerly been a fact-checking editor at a Kenya-based FCO and a journalist clarified their perspective on prebunking:

> *“I would say prebunking is different from journalism. As a journalist you tell a story, and you use data and facts as a part of it. Prebunking focuses educating the public how misleading information works so that someone is able to understand immediately when they see a misleading or false claim… It is like a vaccine… We usually publish a summary of events and known facts and attempt to warn [our audience] against unwarranted speculation, especially if the facts aren’t available.”*

In prebunking we find that FCOs attempt to explain false claims, not through their epistemology, but rather their semantic or rhetorical frames, and through their structured propagation. The problem with misinformation/disinformation, in this instance, is not primarily that they are false, but rather how these claims interact with the wider environment. This brings us to two important observations which can further drive our central argument. First, rather than deliberating the epistemological nature of claims, as it may appear, FCOs main objective is to ensure that the flow of information across digital spaces doesn’t fluctuate widely. Second, FCOs must be perceived as ‘unbiased’ for them to effectively ensure the consistency of information and flag any development that disrupts the information environment.

This explains the need for the FCOs to be perceived as unbiased. While it would be highly unethical for fact-checkers to fabricate the truth or falsehood of a claim, they can engage in managing the perception of bias through case selection across political partisan lines. We explored this in the interviews by asking questions about structural bias.

> *“When we select [claims] to check for publishing, we try to make sure that among political claims it is not a single side that is being labelled repeatedly. It is not very difficult because politicians from all political parties make statements that can be false… In our weekly digest summarizing key fake news throughout the week, we try to make sure all major political parties are represented… No one can accuse us of favouring one side.”*

## 7. Role of the IFCN

We should examine the role of the International Fact-Checking Network (IFCN) in this context. Most major social media platforms like Meta, Google, and Tiktok require fact-checking organisations to be signatories of the IFCN code of principles (International Fact-Checking Network). This makes IFCN’s code of principles extremely important in ensuring fact-checkers’ ability to sustain their operations. IFCN also offers ‘benefits’ to signatories including networking opportunities with its partners, grants, and discounted access to search and analytical tools necessary for fact-checking operations (International Fact-Checking Network).

The International Fact-Checking Network administers membership through a formal application and renewal process tied to its Code of Principles. An organization seeking to become a signatory must first review the Code and submit an eligibility form through the IFCN portal so staff can determine whether it meets the basic requirements, which we will discuss shortly. If the organization is deemed eligible, it is invited to complete a full application and pay an application fee, which is used to cover the cost of an external assessment. Once submitted, the application is assigned to an independent external assessor with expertise in journalism and fact-checking, often chosen for familiarity with the applicant’s regional and media context (International Fact-Checking Network). The assessor evaluates the organization’s published work and public disclosures against each element of the Code, including transparency of sources, funding, methodology, and corrections practices. If shortcomings are identified, the applicant may be asked to make changes and clarify its practices. The assessor then submits a recommendation, after which the IFCN Advisory Board makes the final decision on whether the organization is verified as a signatory. Once an organization is verified, signatory status is not permanent. IFCN requires regular renewal to ensure continued compliance with the Code.

The IFCN’s code of principles directly shape the practices that we have encountered extensively among FCOs. As an example, Principle #1 of the code requires FCOs to not “unduly concentrate its fact-checking on any one side” and to ensure that there is a “policy on non-partisanship for staff on its site”. We have already noted how FCOs navigate the former, i.e. the policy to not unduly concentrate fact checking towards any particular entity or group. A Kenyan fact-checker gives us an outline of how the policy on non-partisanship is implemented and its interpretation:

> *“We were asked to be very careful with what we posted on social media, even on our personal accounts. If we are perceived to have a bias, especially towards particular political parties, it could be used to delegitimize our work… [a colleague] had several years before he started working as a fact-checker, shared some posts on Facebook that supported [a particular candidate]. Someone searched through the posts, took a screenshot and shared it online as evidence that he was ‘biased’… He had to publicly apologize and dissociate his statement [from the FCO he was employed at] and state that this was an opinion he had held long back and had no political preferences currently.”*

IFCN’s code of principles, while primarily aimed at regulating standards of FCOs, can shape fact-checkers’ work far beyond the formal ambit of its control. In the previous example we noted how the code shaped the way staff at FCOs could conduct themselves including their own political or social commentary on social media platforms.

As the IFCN itself notes, signatories can benefit from being invited to 3PFC programs, which can be a significant source for revenue. We heard from one fact-checker, who had been formerly employed with a now defunct FCO, how the non-renewal of an IFCN certification affected the business. The FCO had made a business decision to transition towards government and corporate clients. While the exact sequence of events is unclear, according to the interviewee, the decision made them ineligible for renewal of their IFCN certification:

> *“Once [the FCO where interviewee was employed] lost its IFCN certification, we couldn’t secure the [3PFC] contracts with Meta… The organizational leadership tried to secure other revenue sources including alternative arrangements with some big-tech companies but that didn’t work either… In a few months, a majority of us were laid off.”*

Given the restrictions and limitations placed on FCOs’ functioning that is required for adherence to IFCN’s certification, some FCOs have deliberately made the decision to not align with all the Code of Practices (and by extension 3PFC contracts). One correspondent and researcher at a major FCO that isn’t a signatory to IFCN’s code of practices explains:

> *“[The FCO where the interviewee is employed] made the deliberate decision to not join any 3PFC program with Meta, TikTok, or anyone. Keeping our operations independent has meant that we are able to tackle more contentious fake news and narratives directly… We do address false claims on a wide range of issues including political claims and we address claims that we find spreading rapidly or causing the most harm, but we do not want to be restricted on what we can fact check… We almost exclusively rely on crowdfunding and contributions from our readers.”*

## 8. Political Economy of Disinformation and Counter-Disinformation

Our proposal here is to engage the study of fact-checking (or more precisely the frameworks of truth validation) with the literature on digital labour. Before we move towards the exploration of digital labour, it is necessary to quickly put together the observations we have already made so far. X/Twitter’s Community Notes rely on the situating ‘raters’ based on their previous ratings on notes onto a linear scale, and then using the scale to segment the ratings on the note. The system is designed around ensuring that raters who ‘generally disagree’ must agree before a note is published. In the case of FCOs, fact-checks emerge as a commodity produced through adherence to standardized metrics with predictable outcomes. We propose that the production of fact-checks and community notes can be understood as an outcome of digital labour congealed into their respective processes.

While there are multiple competing definitions for digital labour (Gandini, 2021), the one we will use for our purposes draw upon the work of Christian Fuchs (2014). Labour here is defined in the classical Marxist sense i.e. through its role in the production of value within the relevant mode of production. Very broadly, a key feature of labour lies in its reproducibility by ensuring a largely similar outcome can be ensured through overall control of the production process. That means labour is something that can be repeated with reasonable consistency to produce a commodity (with a ‘use value’ and an ‘exchange value’). Hardt and Negri (2004) advanced the concept of ‘immaterial labour’ as labour “that creates immaterial products, such as knowledge, information, communication, a relationship, or an emotional response”. The question to us becomes what role does the commodity that comes to us in the form of ‘fact-checks’ or ‘community notes’ play?

Dallas Smythe’s (1977) intervention into the theoretical debates on mass media led to the conceptualization of ‘Audience Commodity’ as an analytical category. The bidirectional nature of the relationship complicates the production-consumption binary, which leads us to the more complex terrain of ‘prosumption’ (Ritzer, 2015). At the same time, news has been identified as a ‘double commodity’ due to the fact that it is evaluated from two different directions (McManus, 1992). It is partly paid for by readers/viewers who may pay a monthly subscription charge and partly by advertisers who pay for the ‘attention’ of readers/viewers. The decline of revenue for ‘legacy’ and traditional news media, associated with the rise of social media platforms, and the consequent rise of sustained and organized disinformation on the same platforms are understood to be interlinked (Bakir & McStay, 2018; Myllylahti, 2018; Morris, 2020). While the structural incentives for such ‘fake news’ have always been in existence as James Morris (2020) notes, the rise of big tech dominated social media has further allowed monopolist tendencies to dominate the news ecosystems (Saha, 2024).

This is a challenge for social media platforms and the big tech companies that own them. Rebuilding a functional news ecosystem would be far too expensive, and at the same time they need an effective hierarchy of information on their platforms for them to be of any use to users. The incentive for platforms is to ensure that fact-checks and community notes provide an opportunity to manage the flow of information on the platform, while users can use the fact-checks to navigate the same information (Saha, 2024). Two variants of digital labour can be seen interacting here, (1) the uncompensated ‘socially mediated labour’ of the users/prosumers (Casilli, 2017; Fuchs, 2014, pp. 254-258), and (2) the labour performed by editors or factcheckers for FCOs and the raters or writers of Community Notes.

This problem of bias mitigation is not limited to the fact-checking either with research showing that crowdsourced data annotation for machine learning taking a similar approach where “annotator selection is treated as a task-agnostic optimization problem, where suitability is defined by heuristic proxies: historical accuracy, completion latency, and low inter-rater disagreement” (Munir, et al., 2026). Under such an approach contradictory symbols are treated as ‘noise’ to be denoised via majority voting and probabilistic inference, thus missing out on critical information on the ambiguity in context. As with digital labour that goes into data annotation, the various forms of fact-checking labour need to be examined in terms of their governance for the production of a ‘consensus’.

We come back the question of bias and neutrality here. It is generally understandable why these frameworks of truth validation would attempt to present themselves as unbiased, as a digital replication of the ‘fairness doctrine’. We can very briefly draw upon existing critique of the same before we formulate our position on the question. The first can be deemed the political economy critique drawing upon the works of Herbert Schiller (1971), where such attempts at balancing perspectives serve to obscure the underlying political economy of mass communication while managing the presentation of the same. The second, a more radical approach, can be deemed the discursive boundary critique, which argues that the pursuit of such balanced viewpoints tend to produce elite two-sided debate (e.g., Democrats vs Republicans) while excluding more radical perspectives (Gitlin, 1980; Parenti, 1986). Bias mitigation attempts inscribe the same logic into fact-checking and community notes, allowing the platforms structural control over the systems be it through institutional management as in the case of 3PFC programs or through algorithmic control as with Community Notes.

## 9. Conclusion

We return to the three questions we had initially proposed at the beginning of the paper. First, the norms of factuality of big tech-led social media platforms are established through the platform’s own standards. This determines what content gets flagged, what gets attached with a fact-check or a note, and the continuing visibility of the content. FCOs (especially those that are a part of 3PFC programs) usually measure engagement on the basis of the platform’s own metrics, while Community Notes can be requested by other users.

Second, the frameworks of truth validation don’t actually evaluate the factuality of a claim. Rather the driving force behind such evaluation is explicitly or implicitly is the question of bias. We have argued in this paper that a fact-check or a community note can be understood as a double-sided commodity allowing users to evaluate their consumption and for social media platforms to ensure predictable user engagement on their platforms.

Third, regarding the question of how these systems of truth validation are shaped by the broader political economy of digital platforms, the paper examines how platform incentives, governance structures, algorithmic management and financial arrangements influence the design and functioning of truth validation. We find these aforementioned frameworks engage with the operative logic of bias mitigation and produces the commodity in the form of a fact check. We find that the production of commodified truth validation, if examined through the lens of ‘digital labour’, be it the unpaid prosumer labour of Community Notes contributors or the editorial labour performed by professional fact checkers, can help develop a deeper understanding of the ‘value’ produced by these systems of truth validation.

Given the growing challenges faced by FCOs as social media platforms continue to push back against accountability and transparency, it might be an opportune moment to examine the shortcomings of the current arrangements. Should fact-checkers limit themselves to the boundaries on fact-checking set by arbitrary notions of ‘bias’? Should community notes’ algorithms continue to emphasize consensus? These are some of the questions we believe that emerge from the current theoretical juncture and must be pursued further with a critical lens.